# Semi-Empirical Model of DBD Plasma Thrust at Sub-Atmospheric Pressures

Nadav Friedman,[*] Kostiantyn Kuzmenko,[†]

Technion – Israel Institute of Technology, Haifa, Israel, 3200003

Moshe Berreby,[‡]

IARD Sensing Solutions Ltd. Kibbutz Yagur, 3006500 Israel

David Greenblatt[§]

Technion – Israel Institute of Technology, Haifa, Israel, 3200003

## Abstract

Ambient pressure strongly influences dielectric barrier discharge (DBD) plasma actuators, yet its effects remain incompletely characterized in practical thrust and body-force models. Here, a compact semi-empirical model is developed that couples pressure and applied voltage through a pressure-dependent characteristic discharge voltage. The model is calibrated against experiments spanning 101 to 11 kPa, multiple dielectric materials and thicknesses, voltages, and excitation frequencies. It captures the non-monotonic pressure dependence of thrust and yields the observed linear variation of optimum pressure with applied voltage. Below this optimum, electrical power continues to increase while thrust decreases, resulting in rapidly deteriorating thrust-to-power effectiveness. Schlieren and optical measurements reveal a progressively stronger flow response and more spatially extended plasma with decreasing pressure. The characteristic streamwise emission length increases from approximately 2.2 to 8.4 mm between 101 and 31 kPa, accompanied by substantial changes in its spatial decay. Finally, phase-resolved optical emission is combined with independently measured mean thrust to construct an experimentally informed body-force model. The optical measurements prescribe the relative spatial and intra-cycle forcing, while the measured thrust determines its magnitude. A pressure-dependent wall-normal distribution estimated from the long-exposure measurements using a literature-based geometric closure completes the spatial representation over 31–101 kPa.

[*] MSc. Student, Faculty of Mechanical Engineering.

[†] PhD. Student, Faculty of Mechanical Engineering.

[‡] Ph.D. Head of Modeling Group and Project Manager.

[§] Professor, Louis and Helen Rogow Chair in Aeronautical Engineering. Faculty of Mechanical Engineering, AIAA Associate Fellow, davidg@technion.ac.il (corresponding author).

# Nomenclature

## Roman symbols

| | | |
|---|---|---|
| $C_0$ | = | proportionality coefficient in the semi-empirical thrust model (N/m) |
| $C(p,V)$ | = | coefficient for the phase-resolved body-force model ($N/m^3$) |
| $E$ | = | electric field strength (V/m) |
| $\vec{E}$ | = | electric field vector (V/m) |
| $\vec{f}_b$ | = | electrohydrodynamic body-force density ($N/m^3$) |
| $f_x$ | = | streamwise component of body-force density ($N/m^3$) |
| $H(y)$ | = | normalized wall-normal body-force distribution (–) |
| $I_n$ | = | spanwise-averaged plasma-emission intensity (–) |
| $\hat{I}$ | = | normalized spanwise-averaged plasma-emission intensity (–) |
| $i$ | = | current (amps) |
| $k$ | = | pressure coefficient of the characteristic discharge voltage (kV/kPa) |
| $m$ | = | voltage exponent in the thrust model (–) |
| $n$ | = | pressure exponent in the thrust model (–) |
| $p$ | = | ambient pressure (kPa) |
| $p_{\text{max}}$ | = | pressure corresponding to maximum thrust (kPa) |
| $P_{\text{eff}}$ | = | cycle-averaged electrical power (W) |
| $T$ | = | mean actuator thrust per unit span (N/m) |
| $V$ | = | applied peak-to-peak voltage (kV) |
| $V_d$ | = | characteristic discharge voltage (kV) |
| $V_0$ | = | intercept of the characteristic discharge-voltage relation (kV) |
| $x$ | = | Streamwise coordinate (mm) |
| $x_0$ | = | streamwise position at the beginning of the emission decay (mm) |
| $y$ | = | wall-normal coordinate (mm) |

## Greek symbols

| | | |
|---|---|---|
| $\delta_f$ | = | characteristic wall-normal forcing length scale (mm) |
| $\varepsilon_r$ | = | relative dlectric permittivity (–) |
| $\Lambda$ | = | ratio of wall-normal to streamwise characteristic length scales (–) |
| $\ell_x$ | = | characteristic streamwise plasma-emission decay length (mm) |
| $\mu$ | = | exponent of the wall-normal force distribution (–) |
| $\nu$ | = | exponent of the streamwise emission decay (–) |
| $\rho_c$ | = | space-charge density ($C/m^3$) |
| $\phi$ | = | phase within the AC excitation cycle (rad) |
| $\tau$ | = | dielectric thickness (mm) |

# 1 Introduction

Dielectric barrier discharge (DBD) plasma actuators are widely used for active flow control due to their simple structure and fast response [1,2]. They consist of two asymmetric electrodes separated by a dielectric and powered by high-voltage AC. The resulting electric field ionizes the surrounding gas, accelerating charged particles that transfer momentum to neutral molecules. This electrohydrodynamic (EHD) effect produces a near-wall jet (“electric wind”) capable of modifying boundary-layer behavior and generating thrust. Actuator performance depends strongly on ambient pressure, which influences plasma density, ion transport, and collision frequency. Several experimental investigations have examined the influence of sub-atmospheric pressure on plasma actuator performance by measuring induced flow velocity or actuator thrust across a range of pressures [3-6]. These studies consistently demonstrate that actuator performance exhibits a non-linear dependence on pressure, with peak thrust often occurring at intermediate pressures below atmospheric conditions. At very low pressures, reduced mass density and fewer collisions weaken the EHD force and decrease thrust. Performance is also affected by voltage, frequency, and actuator geometry.

Models for predicting thrust include phenomenological body-force, circuit-based, reduced-order analytical, and empirical approaches. Phenomenological models, such as those by Shyy et al. [7] and Suzen-Huang [8], represent the plasma as a prescribed or computed body force but do not explicitly account for pressure, which is instead embedded in empirical parameters. Circuit models [9] capture electrical behavior, with pressure effects introduced indirectly through discharge characteristics. Analytical and semi-empirical models have also been developed to predict actuator thrust directly [10–13]. Of particular relevance, Yoon and Han [12] incorporated ambient pressure into a general one-equation thrust model through its influence on air density and ignition voltage. Although their model was extensively validated against thrust measurements obtained under different actuator and operating conditions, a systematic experimental validation of its predicted pressure dependence was not presented. Tang et al. [13] subsequently developed empirical relations linking discharge current and wall-jet momentum to applied voltage and frequency. They found the wall-jet momentum to be approximately proportional to the total discharge current over the conditions investigated, thereby providing a reduced-order means of estimating momentum injection from electrical operating parameters. Ambient pressure, however, was not varied in their study. Hence, although ambient pressure has been incorporated explicitly into some thrust models, systematic experimental assessment of the predicted pressure dependence remains limited, particularly with respect to the non-monotonic variation of thrust and the shift in optimum pressure with applied voltage.

The principal objective of this research is therefore to develop a compact semi-empirical model in which ambient pressure and applied voltage are explicitly coupled through a pressure-dependent characteristic discharge voltage, thereby capturing both the non-monotonic pressure dependence of thrust and the pressure corresponding to maximum thrust. A dedicated set of experiments employing different dielectric materials, thicknesses, voltages, and excitation frequencies over a broad range of sub-atmospheric pressures is used to calibrate the model and assess its ability to represent these pressure-dependent trends across different actuator configurations and operating conditions. Phase-resolved optical-emission measurements are then combined with the measured mean thrust to develop an optically informed representation of the spatial and intra-cycle phase distribution of the body force.

# 2 Semi-Empirical Average-Thrust Model

The average thrust generated by a dielectric barrier discharge (DBD) plasma actuator originates from the electrohydrodynamic (EHD) body force produced by the interaction between the electric field and the space charge within the plasma,

$$\vec{f}_b = \rho_c \vec{E}, \tag{1}$$

This body force drives the flow through momentum transfer from charged particles to neutral molecules [1,14]. Under simplified assumptions, the charge density scales with the electric field gradient (Gauss’s law), leading to a quadratic dependence of force on electric field strength [15]. Since $E \sim V / d$, this yields the classical scaling $T \propto V^2$. Experimental observations, however, indicate that the relationship between thrust and voltage is generally nonlinear and better described by a power law of the form $T \propto V^m$, where $2 \lesssim m \lesssim 3.5$ [1,2,16]. The exponent $m$ reflects nonlinear ionization processes, variations in plasma volume, and changes in discharge structure with increasing voltage [1,17].

Ambient pressure influences thrust through its effect on neutral density and plasma properties. These combined effects can be represented using a generalized (or lumped) pressure exponent, leading to the baseline scaling

$$T \propto p^n V^m, \tag{2}$$

where the empirical component $n$ accounts for pressure-dependent changes in neutral density, ion mobility, and discharge structure [1,18]. To represent the pressure dependence explicitly while retaining a compact formulation, Paschen-type scaling is introduced for the characteristic discharge voltage. In the pressure range of interest, characteristic discharge voltage is approximated as varying linearly with pressure,

$$V_{\mathrm{d}} = k\, p + V_0, \tag{3}$$

consistent with the high-pressure branch of Paschen’s law [19,20], where the constants $k$ and $V_0$ are determined empirically. This introduces a coupling between pressure and the effective driving voltage, such that the thrust scaling becomes

$$T = C_0 \left( \frac{p}{p_{\mathrm{ref}}} \right)^n \left( \frac{V - V_{\mathrm{d}}}{V_{\mathrm{ref}}} \right)^m. \tag{4}$$

where $C_0$ (N/m) is a proportionality constant, and the reference values $p_{\mathrm{ref}} = 1 \text{ kPa}$ and $V_{\mathrm{ref}} = 1 \text{ kV}$ are inserted to maintain dimensional consistency. Equations (3) and (4) provide a compact semi-empirical model that captures the coupled influence of applied voltage and ambient pressure on actuator thrust while remaining consistent with observed nonlinear voltage scaling.

# 3 Experimental Setup

Experiments were conducted in a benchtop acrylic vacuum chamber with internal dimensions of $50.8 \times 50. 8\times 50.8$ cm, and a wall thickness of 3.81 cm (see Figure 1). The chamber was equipped with a removable top lid to facilitate installation and adjustment of the experimental apparatus, and the chamber pressure was monitored using a WIKA Bourdon-type pressure gauge (0 to −100 kPa; ±1% FS accuracy) mounted on the lid. The thrust generated by the DBD plasma actuator was measured using a Vibra AJ-220E laboratory precision scale placed on the floor of the chamber. The actuator was positioned directly on the scale so that the generated thrust force could be measured from the change in the indicated mass (tare).

Single DBD plasma actuators were employed, with a length of 100 mm, where both the exposed and encapsulated electrodes each had a width of 10 mm and a thickness of 50 µm. Individual actuators were constructed from PTFE (Teflon™), epoxy resin, High-Density Polyethylene (HDPE), and silicone rubber with thicknesses between 0.45 and 6 mm. The manufacturer-specified dielectric constants were 2.1, 3.5, 2.3, and 2.9 respectively. The actuators were powered using a modified Minipuls 2 high-voltage generator (GBS Elektronik GmbH), consisting of an externally controllable transistor half-bridge coupled to a high-voltage transformer cascade, with voltage amplitudes up to 26 $kV_{pp}$ (110 W) and frequencies of up to 30 kHz. The generators required an external input signal and a DC input voltage of up to 40 V, which was supplied by a CPX400D dual 420 W DC laboratory power supply.

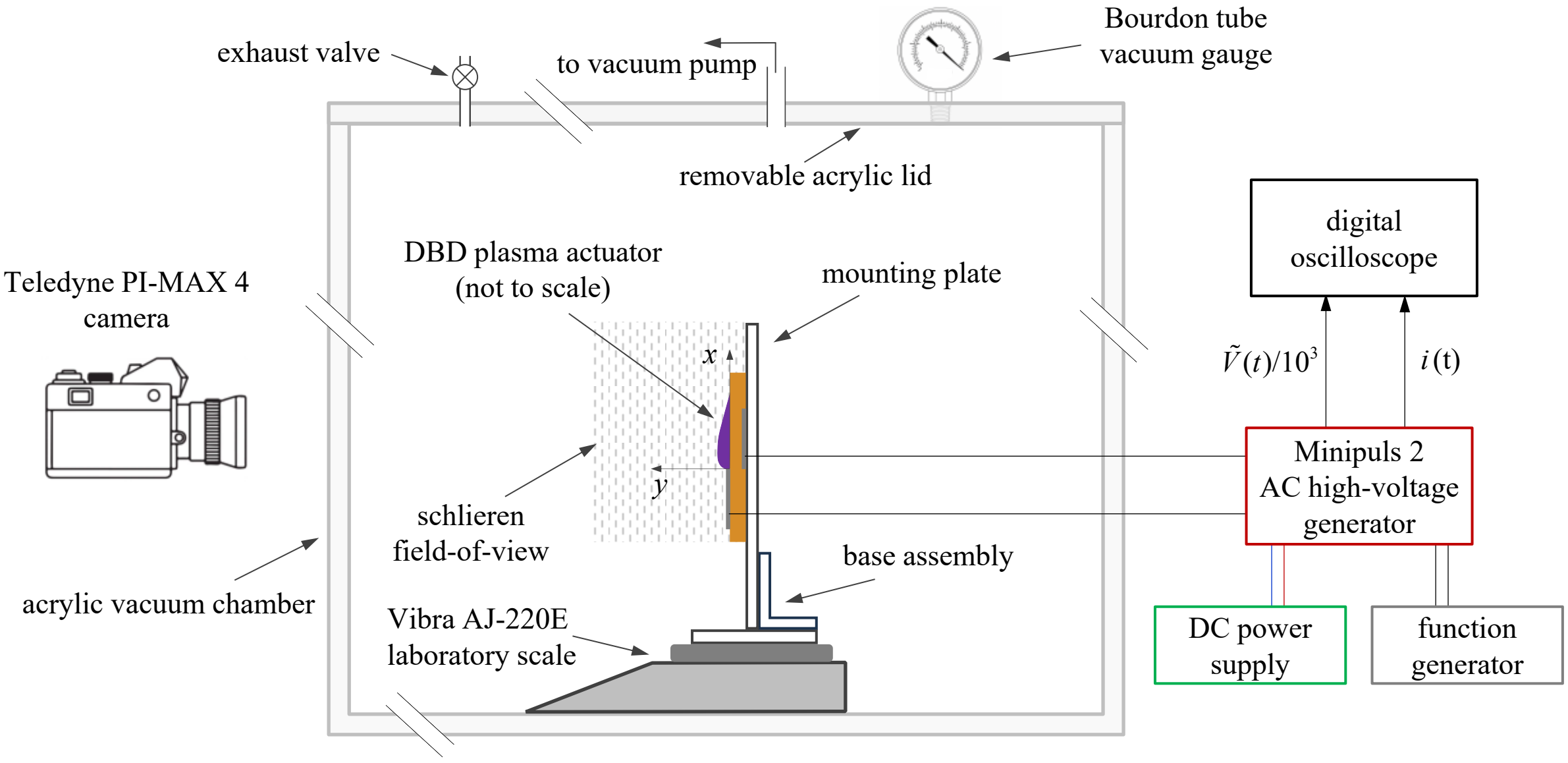

Figure 1. Schematic of the experimental setup used for load, schlieren, and light-emissions measurements.

A Z-type schlieren system was used to acquire images of the evolving flow produced by the actuator (see Figure 1). It employed a collimated white-light source (Thorlabs MCWHL5-C1, 440 mW), two 152 mm diameter parabolic mirrors, an iris diaphragm as the “knife edge,” and an imaging lens. Recording was performed at 4,807 frames/second using a TMX Phantom 6410 camera that was triggered at initiation of the voltage input to the actuator. Additional short gate-time (2 μs) plasma light emission measurements, within the oscillation cycle, were performed using an ICCD Teledyne PI-MAX 4 camera (see Figure 1, left).

The estimated uncertainty in each pressure reading was ±1.4 kPa (95% coverage), including gauge accuracy and visual reading uncertainty. Thrust measurement repeatability was assessed systematically for the 3 mm PTFE actuator operated at 20 kHz. For mean thrust values exceeding 0.05 g/m, individual thrust measurements deviated from their corresponding mean values by less than 10%. At pressures above 30 kPa, deviations were less than 15%, while larger deviations of 30%, were observed at lower pressures. No clear systematic dependence of the relative thrust deviations on applied voltage was observed. Based on $10^5$ excitation cycles, the RMS variation in peak-to-peak voltage did not exceed 150 V. The absolute uncertainty in cycle-averaged electrical power generally increased with applied voltage, was predominantly below 0.05 W for voltages below 15 kV, and did not exceed 0.21 W over the range investigated.

# 4 Results and Discussion

## 4.1 Thrust Measurements & Modelling

Sample experimental data and model results for different dielectric materials and thicknesses, as well as driving voltages and frequencies for the pressure range are shown $11 \text{ kPa} \le p \le 101 \text{ kPa}$ in Figure 2. For each actuator configuration, the model was calibrated against the measured pressure-dependent thrust data using $m = 2$, with $C_0$, $n$, $k$, and $V_0$ determined by least-squares fitting (Table 1). Consistent with prior investigations, actuator thrust increases with applied voltage, and peaks are observed at sub-atmospheric pressures. Despite its simplicity, the calibrated model represents the measured thrust-pressure dependence well and, importantly, reproduces the systematic shift of the thrust maximum toward higher pressure with increasing voltage. In particular, it can be seen that the peak thrust values correspond to higher pressures $p_{\max}$ as voltage increases and the model reflects this. By setting $\partial T / \partial p = 0$ in equation (4) and substituting equation (3), we can show that the peaks increase linearly with voltage, namely

$$p_{\max} = \frac{n(V - V_0)}{k(n+2)}. \tag{5}$$

This useful result derives directly from the relatively simple functional form described in section 2. Equation (5) also shows that $p_{\max}$ depends only weakly on the generalized pressure exponent $n$, which falls in the range $1.27 \le n \le 1.73$ for the present actuator configurations (see Table 1). Since there is nothing unique about atmospheric pressure apart from convenience, the model further implies that peak thrust may occur above atmospheric pressure if the applied voltage is sufficiently high.

Table 1. Model constants of equation (4) determined by least-squares for different dielectric materials $(m = 2)$.

| material & thickness | $f$ (kHz) | $R^2$ | RMSE | $C_0$ (N/m) | $n$ | $k$ | $V_0$ (kV) |
| --- | --- | --- | --- | --- | --- | --- | --- |
| 3 mm PTFE | 20 | 0.987 | 0.059 | $5.530 \times 10^{-6}$ | 1.72 | 0.105 | −3.704 |
| 3 mm PTFE | 30 | 0.987 | 0.054 | $8.225 \times 10^{-6}$ | 1.65 | 0.0955 | −1.491 |
| 1.5 mm PTFE | 20 | 0.948 | 0.160 | $2.995 \times 10^{-5}$ | 1.27 | 0.0540 | 2.858 |
| 6 mm HDPE | 20 | 0.992 | 0.019 | $3.691 \times 10^{-6}$ | 1.73 | 0.174 | −3.659 |
| 0.45 mm silicone rubber | 20 | 0.954 | 0.085 | $4.059 \times 10^{-5}$ | 1.30 | 0.0602 | 3.195 |
| 3 mm epoxy resin | 20 | 0.983 | 0.046 | $7.662 \times 10^{-6}$ | 1.72 | 0.0903 | 1.722 |

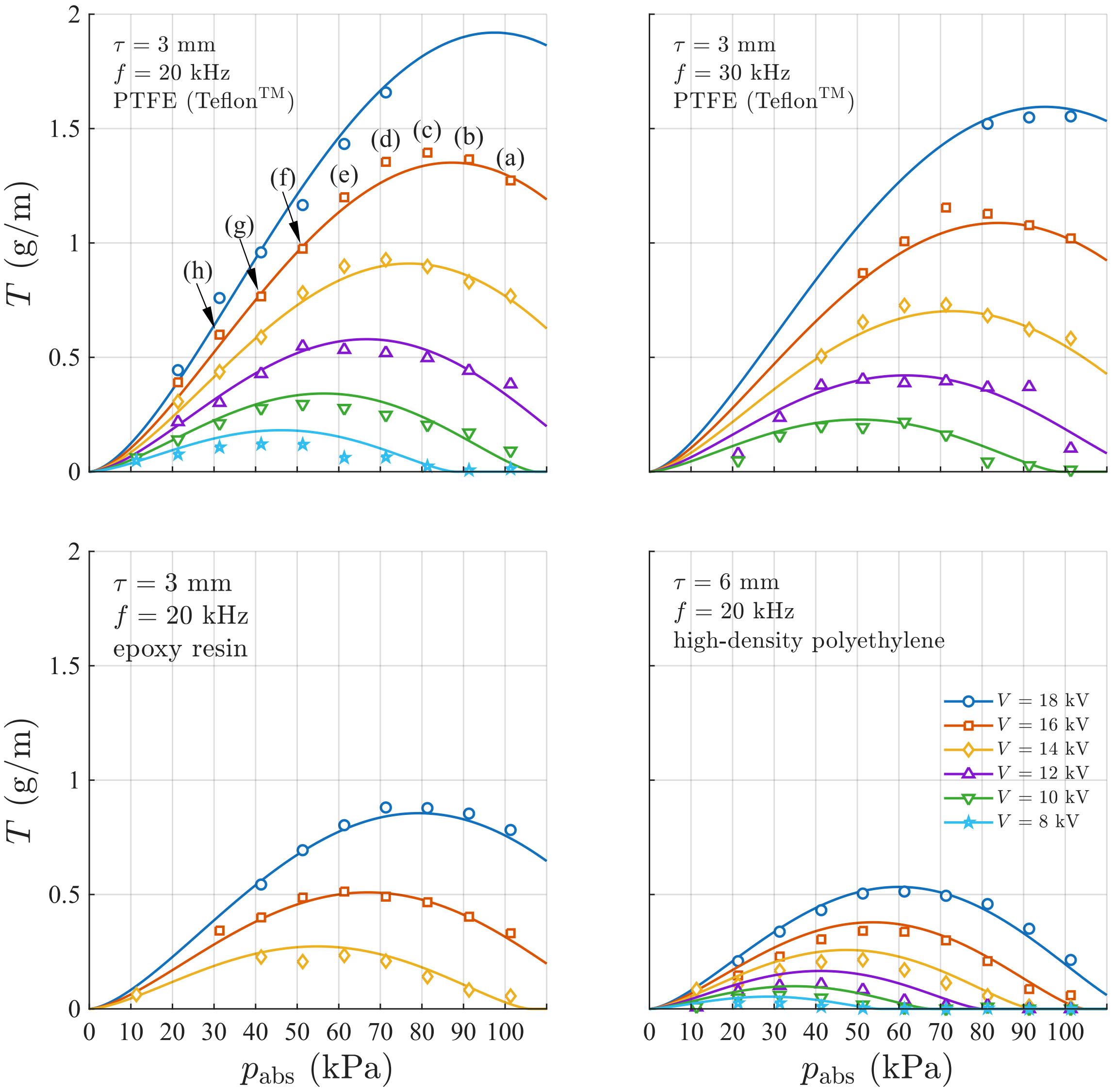

Figure 2. Actuator thrust data and model results for different voltages, dielectric materials, dielectric thicknesses, and excitation frequencies: (a)-(h) see Figure 4.

The instantaneous voltage and current were sampled at a rate of 90 MS/s, and the cycle-averaged electrical power was calculated according to

$$P_{\text{eff}} = \frac{1}{T_c}\int_0^{T_c} \tilde{V}(t)\,i(t)\mathrm{d}t, \tag{6}$$

over $10^4$ cycles, where $T_c$ is the excitation period, and $\tilde{V}(t)$ and $i(t)$ are the instantaneous voltage and current, respectively. $P_{\text{eff}}$ increases monotonically with decreasing ambient pressure for all applied voltages (Figure 3, left), with the increase becoming particularly pronounced at the lowest pressures. This trend is consistent with Soni and Roy [5], who similarly observed monotonically increasing power consumption with decreasing pressure over the range 13–101 kPa. The increase is consistent with the increasing reduced electric field $E/N$ and associated changes in discharge development at reduced pressure, including the substantial increase in discharge intensity and spatial extent observed in the present optical measurements (see below). The non-monotonic relationship between thrust and electrical power (Figure 3, right) results directly from their different pressure dependences. As pressure is initially reduced, both $P_{\text{eff}}$ and thrust increase; however, below the optimum pressure, $P_{\text{eff}}$ continues to increase while thrust decreases. Thus, the peak does not represent an optimum electrical power itself, but rather the thrust maximum associated with the competing pressure-dependent mechanisms described in Section 4.1. At sufficiently low pressures, progressively greater electrical power therefore produces less thrust, indicating a marked deterioration in thrust-to-power effectiveness.

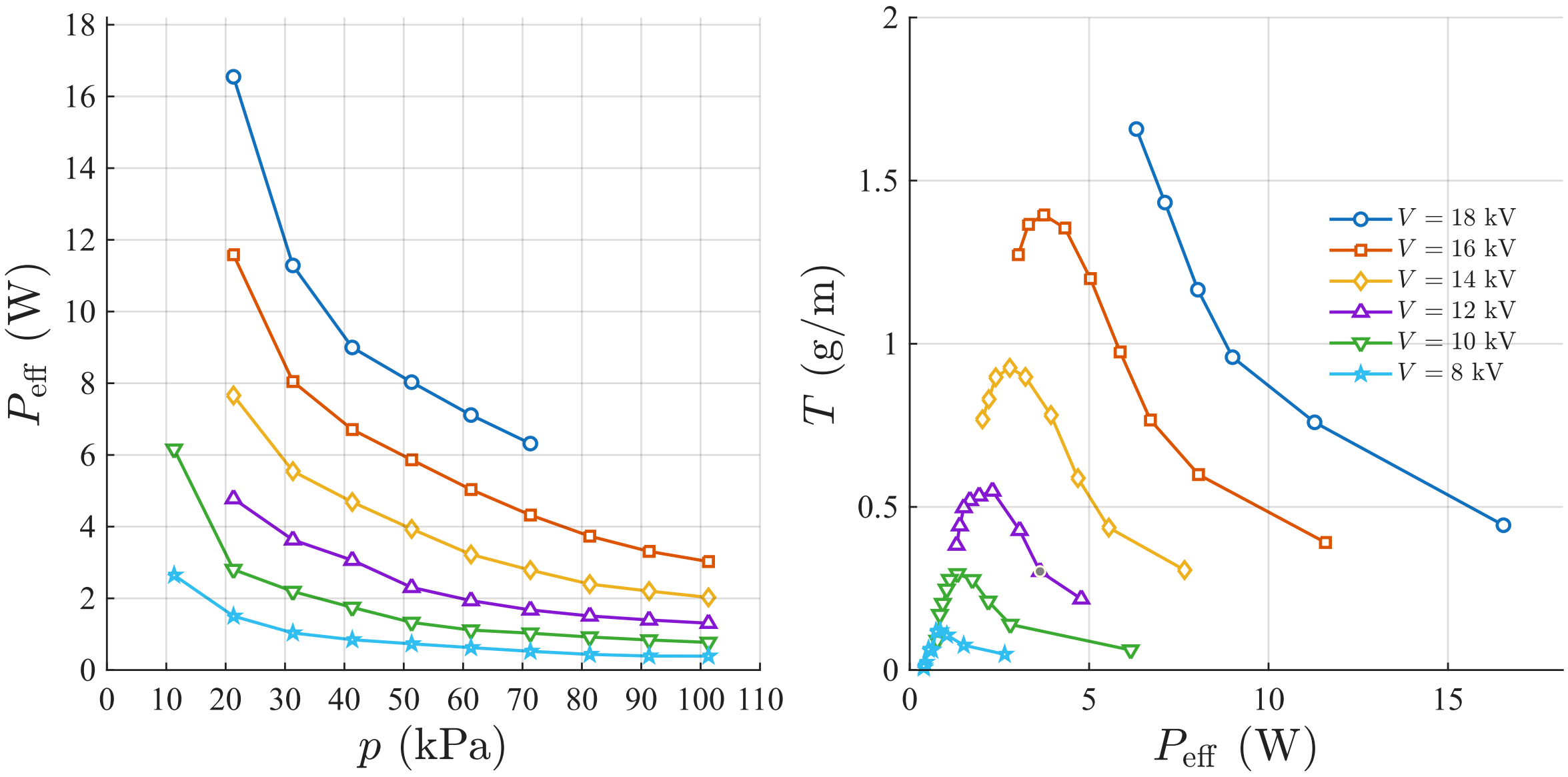

Figure 3. Actuator electrical power as a function of pressure and thrust as a function of power (20 kHz, PTFE, $\tau = 3$ mm).

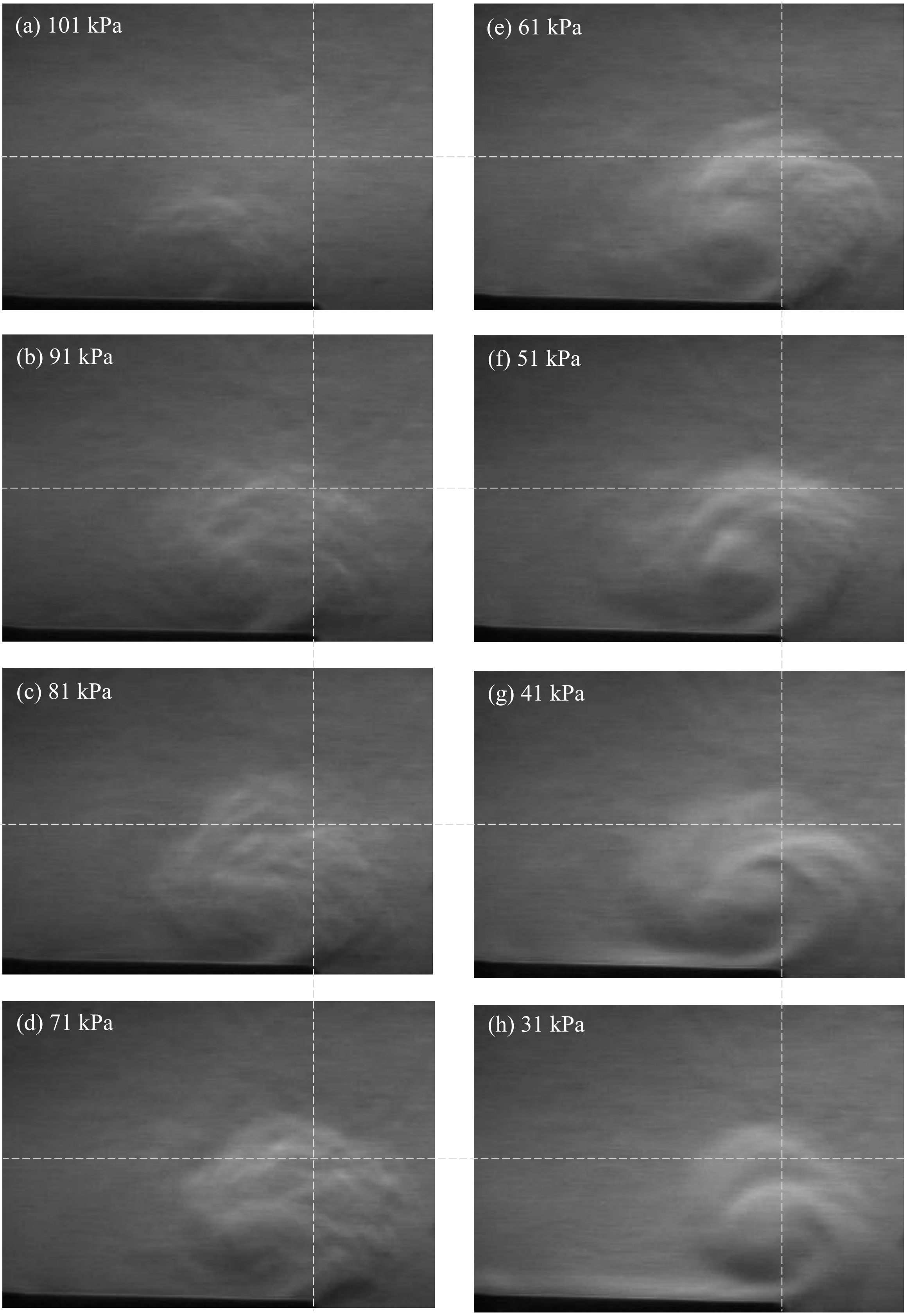

Figure 4. Schlieren images acquired at $t = 20$ ms after initiation of the $V = 16 \text{ kV}_{\text{pp}}$ voltage input to the actuator at different ambient pressures (cf. Figure 2, top-left).

## 4.2 Schlieren Images

The effect of pressure on the induced flow field is illustrated by schlieren images of the starting vortices acquired 20 ms after application of the voltage, for $p = 101$ to 31 kPa, as shown in Figure 4 (a)–(h). The images correspond to $V = 16$ kV for the successively lower pressures indicated in Figure 2 (top left). As pressure decreases, the schlieren structures become progressively more distinct, consistent with stronger thermal and density gradients within the induced flow. This behavior is accompanied by increases in the intensity and spatial extent of the discharge and by increased electrical power consumption at reduced pressure (see Figure 3).

Notwithstanding the differences in image sharpness, the starting vortices advance farther downstream with decreasing pressure, indicating more effective momentum transfer relative to the reduced gas inertia. At fixed applied voltage, decreasing pressure increases the reduced electric field $E / N$ and substantially modifies the ionization, charged-species transport, and spatial extent of the discharge [4-6]. These effects compete with the decreasing neutral density and give rise to the non-monotonic pressure dependence of thrust discussed in Section 4.1. For the conditions shown in Figure 4, their combined effect results in a modest 7% increase in thrust between 101 and 31 kPa, while the substantially reduced gas density produces a more pronounced flow response.

## 4.3 Optical Measurements

Light emissions acquired at 12.5 $kV_{pp}$ and 20 kHz are shown in Figure 5 at $p = 91$ kPa (top), 51 kPa (middle) and 31 kPa (bottom), with corresponding voltage and current measurements. Ten images in each 2µs gate time (vertical dashed lines) were acquired at 5 µs intervals, to produce 10 consecutive phases within the 50 µs (20 kHz) excitation cycle (100 images in total). At each phase, the presented image was constructed by summing the intensity values of the 10 images at each corresponding pixel location, and the grayscale was converted to a purple RGB representation by linearly mapping grayscale intensity from (0,0,0) to (255,0,255).

Decreasing the ambient pressure from 91 to 31 kPa produces a pronounced increase in the spatial extent of the light emission and substantial changes in the temporal structure of the discharge current. During the positive-going voltage phase, the discharge extends progressively farther in the $x$-direction and becomes increasingly filamentary as the voltage approaches its positive peak, particularly at the lower pressures. This extended filamentary emission coincides with numerous discrete current pulses, characteristic of individual streamer or microdischarge events. During the negative-going voltage phase, the emission is considerably more confined to the edge of the exposed electrode and appears as localized, dot-like structures rather than extended filaments. These observations are broadly consistent with phase-resolved electrical and light emissions measurements [1,2,21].

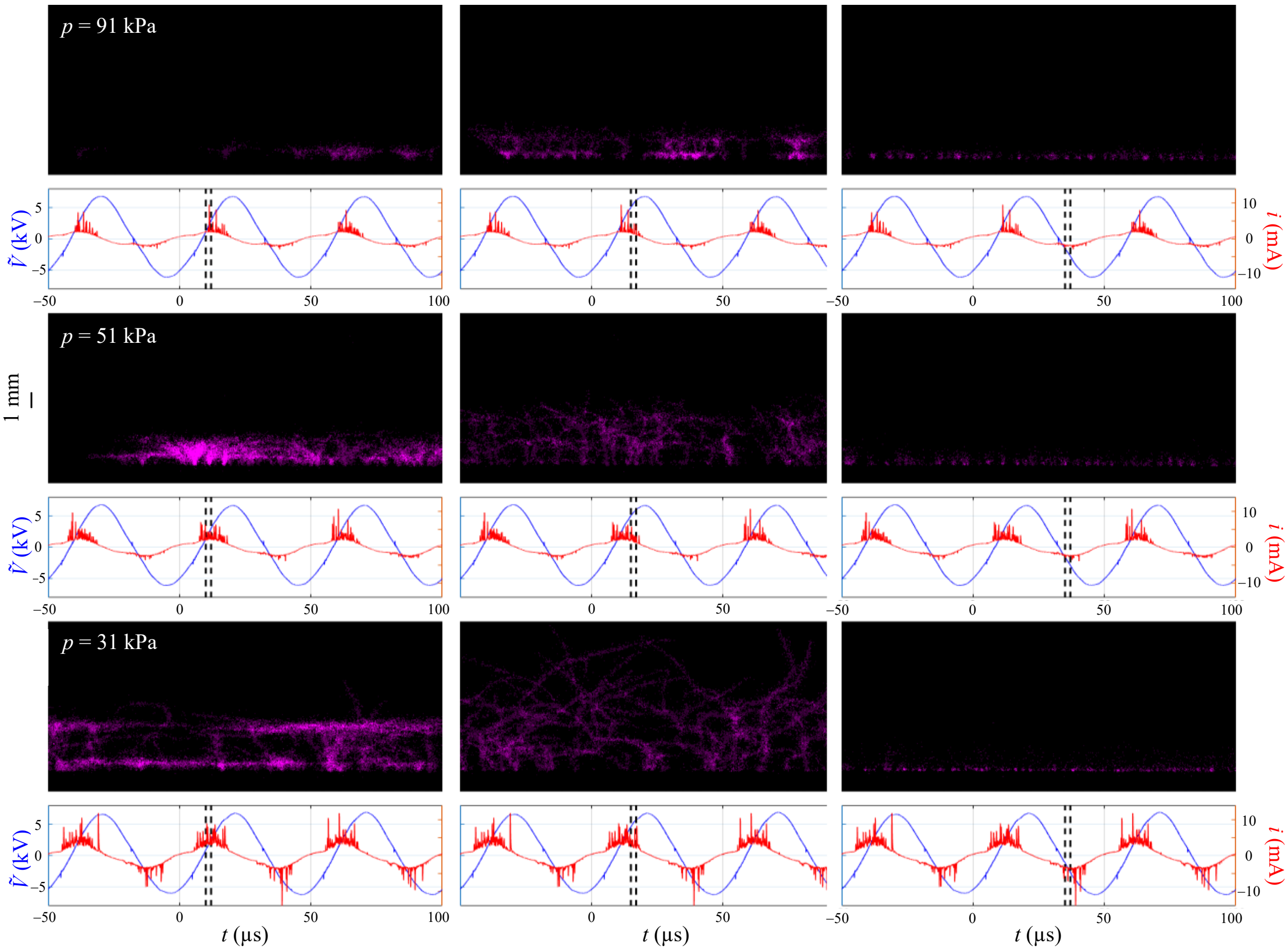

Figure 5. Light emissions at selected gate-times indicated by the vertical dashed lines on the voltage and current traces under each image.

## 4.4 Phase-Resolved Body-Force Model

Combining the cycle-averaged integral force generated by the actuator, described in Section 4.1, with the phase-resolved light emissions provides a means of constructing an experimentally informed representation of the body-force distribution throughout the AC cycle. This is useful because the EHD body force is strongly time dependent and force is generated during both voltage half-cycles, consistent with the PUSH–push mechanism identified experimentally by Enloe et al. [1,21]. Time-resolved and spatially distributed representations of DBD forcing have also been developed by Mertz and Corke [22], while Kotsonis et al. [23] reconstructed the spatial body-force field directly from time-resolved PIV measurements. Dörr and Kloker [24] subsequently evaluated force-term representations derived from experimental flow measurements for implementation in numerical simulations.

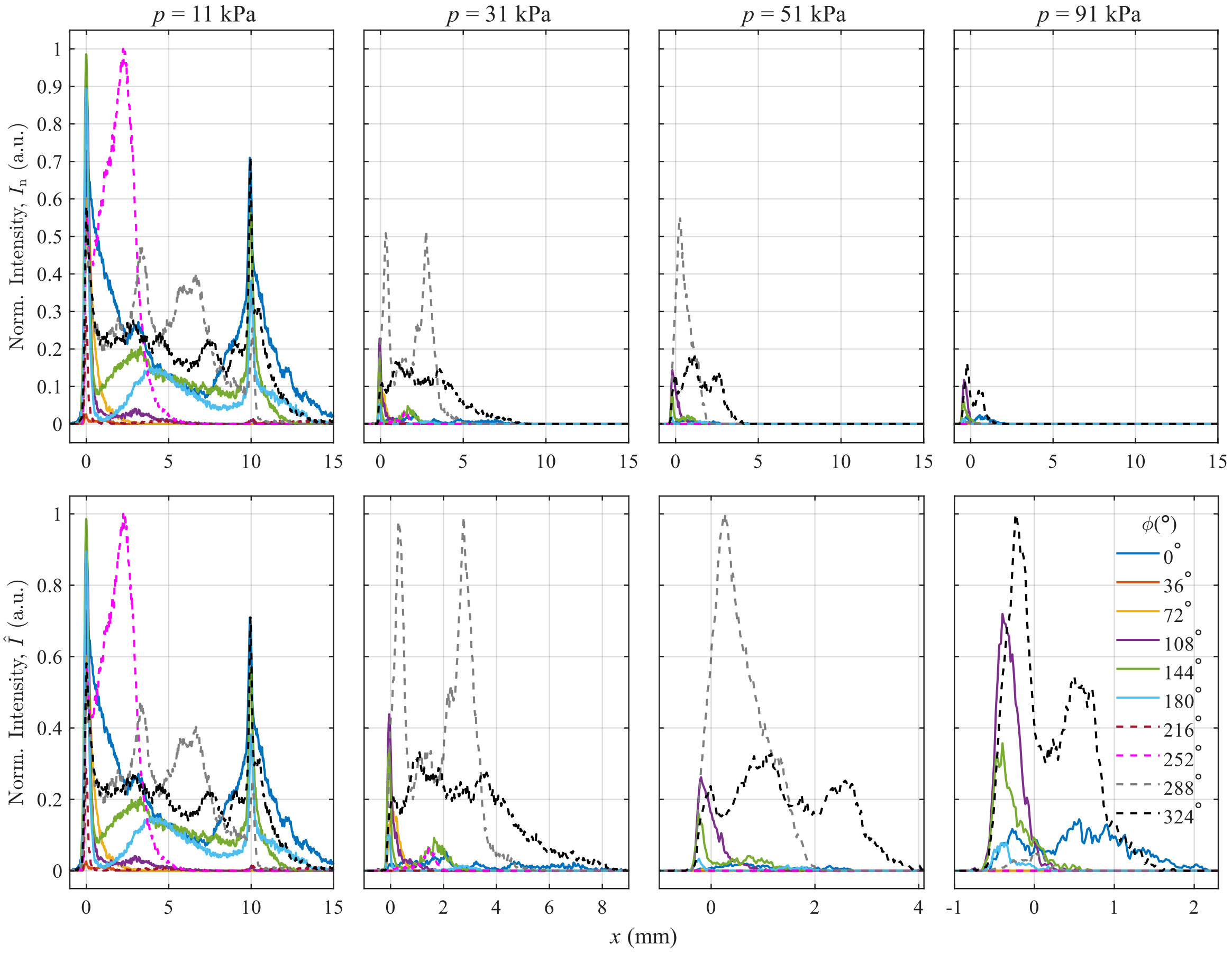

Figure 6. Spanwise-averaged emission intensity versus streamwise position and phase: (top) globally normalized; (bottom) independently normalized at each pressure.

The present optical measurements provide additional experimental information regarding this distribution. Figure 6 shows the spanwise-averaged emission intensity $I_n(x,\phi)$ throughout the voltage cycle and reveals pronounced variations with both streamwise position and phase. Significant discharge activity occurs during both portions of the cycle, where the discharge extends progressively farther downstream as pressure decreases. To further quantify the intra-cycle behavior, the spanwise-averaged emission intensity $I_n(x,\phi)$ was summed over the streamwise extent of the discharge at each phase, yielding $\sum_x I_n(x,\phi)$, as shown in Figure 7. Two distinct periods of discharge activity are observed during each AC cycle, separated by approximately $180°$, with maxima occurring during each voltage half-cycle. This behavior is evident over the entire pressure range, although the relative intensity of the two events varies substantially with pressure. The presence of two distinct intra-cycle discharge events is consistent with the PUSH-push mechanism [1,21], in which force is generated during both voltage half-cycles. Although the optical measurements do not independently establish the direction or magnitude of the corresponding EHD force, they provide direct evidence of the two discharge events associated with this mechanism and further support the use of the optical emission to prescribe the intra-cycle force distribution.

The measurements of Figure 6 and Figure 7 are therefore used to prescribe the relative streamwise and phase dependence of the body force according to

$$f_x(x, y, \phi; p, V) = C(p, V)\hat{I}(x, \phi; p, V)H(y) \tag{7}$$

where

$$\hat{I}(x, \phi; p, V) = \frac{I_n(x, \phi; p, V)}{I_{\max}(p, V)} \tag{8}$$

is the normalized spanwise-averaged emission intensity at a given combination of pressure and voltage. For the body-force reconstruction, the emission intensity is normalized independently at each pressure according to equation (8), such that the optical measurements prescribe the relative spatial and phase distribution rather than the pressure-dependent absolute emission intensity. The wall-normal force distribution is assumed to have the stretched-exponential form $H(y) = \exp[-(y/\delta_f)^{\mu}]$, where $\delta_f$ and $\mu$ are estimated from the long-exposure measurements described in Appendix A for $31 \leq p \leq 101$ kPa. The coefficient $C(p, V)$ is determined by requiring that integration of the instantaneous body force over space and phase, namely:

$$T(p, V) = \frac{1}{2\pi} \int_0^{2\pi} \int_A f_x(x, y, \phi; p, V) dA d\phi \tag{9}$$

exactly recovers the independently measured mean thrust, where $A$ denotes the $(x, y)$ forcing area. Equations (7) to (9) therefore provide a direct connection between the phase-resolved optical measurements and the mean thrust measurements. Spectral characteristics do not scale directly with EHD force across different pressures [25] and thus optical intensity is not assumed to constitute a direct measurement of $\rho_c E$; rather, it provides an experimentally measured weighting of the active discharge. The resulting formulation provides a simple time-resolved body-force model that preserves the measured pressure dependence, spatial development, and intra-cycle structure of the discharge while exactly reproducing the measured mean actuator thrust.

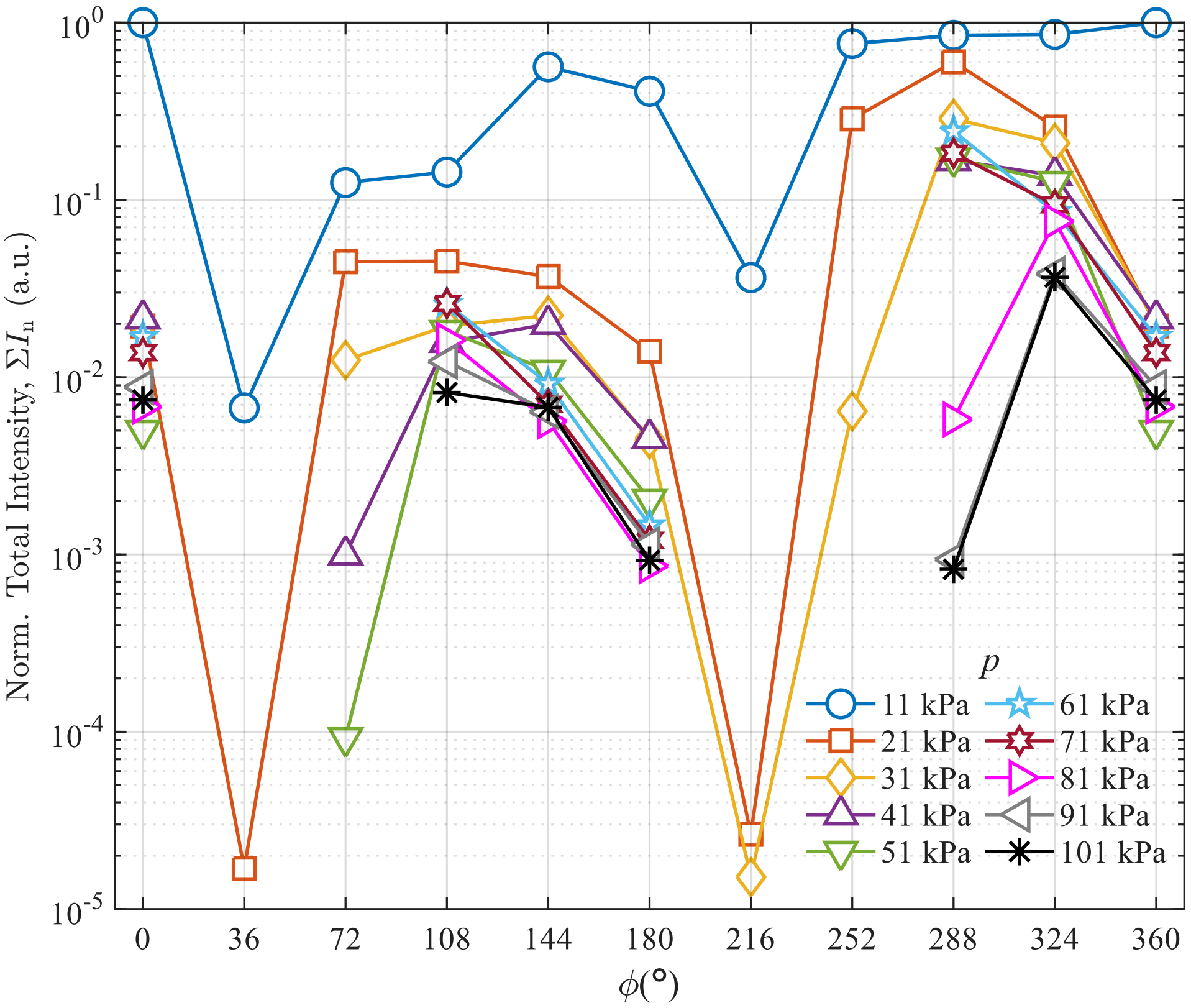

Figure 7. Summation of the spanwise-averaged emission intensity $I_n(x,\phi)$ at each phase and ambient pressure.

# 5 Conclusions

A compact semi-empirical model was developed to describe AC-DBD plasma-actuator thrust as a coupled function of applied voltage and ambient pressure. Calibrated against pressure-resolved thrust measurements, the model captures the non-monotonic pressure dependence over $11 \leq p \leq 101$ kPa for different dielectric materials, thicknesses, voltages, and excitation frequencies. Notably, its functional form yields an explicit expression for the pressure corresponding to maximum thrust and reproduces the experimentally observed linear increase in this optimum pressure with applied voltage. Electrical measurements further show that power consumption increases monotonically as pressure decreases; below the thrust optimum, increasing electrical power is therefore accompanied by decreasing thrust and a marked deterioration in thrust-to-power effectiveness.

Schlieren and optical measurements provide complementary insight into this pressure dependence. Although thrust changes relatively modestly over part of the pressure range, the induced-flow response becomes substantially more pronounced as pressure decreases, consistent with the reduced gas density. Simultaneously, the plasma emission increases in intensity and spatial extent and exhibits substantial changes in discharge morphology. Long-exposure measurements show that the characteristic streamwise emission length increases from approximately 2.2 mm at 101 kPa to 8.4 mm at 31 kPa. The emission decay is approximately exponential at the higher pressures and becomes increasingly non-exponential at intermediate pressures, while below 31 kPa a single stretched-exponential representation is no longer adequate.

Finally, phase-resolved optical measurements reveal two distinct discharge events during each AC cycle, consistent with the push–push forcing mechanism. Combining these measurements with the independently measured mean thrust provides an experimentally informed body-force representation in which the optical emission prescribes the relative streamwise and intra-cycle force distribution, while the measured thrust fixes its absolute magnitude. A pressure-dependent wall-normal length scale, estimated by combining the long-exposure measurements with a literature-based geometric closure, completes the spatial representation over $31 \leq p \leq 101$ kPa. The resulting formulation therefore provides a practical framework for representing the pressure-dependent spatial and intra-cycle structure of DBD forcing while exactly recovering the measured mean actuator thrust.

The present formulation is directly suitable for implementation in CFD as an unsteady momentum-source term. In particular, the experimentally prescribed spatial and intra-cycle forcing can be introduced into laminar boundary-layer simulations to determine the amplitude and spectral content of actuator-induced disturbances and their subsequent amplification. Coupling such calculations with linear stability analysis, followed where necessary by three-dimensional simulations, would provide a direct means of determining whether AC-DBD actuation can trigger boundary-layer transition and how this process varies with ambient pressure.

## Acknowledgements

The authors gratefully acknowledge Prof. Joseph Lefkowitz and Dr. Weronika Senior-Tybora for assistance with the plasma light emission measurements. Generative AI was used to assist with language editing and improving the clarity of the manuscript. The authors were solely responsible for the scientific content, interpretation, and final version of the manuscript.

# Appendix A: Estimation of the Wall-Normal Forcing Length Scale

The pressure dependence of the wall-normal forcing length scale $\delta_f$ used in the relation $H(y) = \exp[-(y/\delta_f)^{\mu}]$ (see Section 4.4) was estimated from spanwise-averaged, long-exposure light-intensity measurements integrated over 1,000 excitation cycles, $I_n(x)$. To relate the wall-normal and streamwise length scales, geometric similarity of the discharge is assumed, namely $\delta_f(p) = \Lambda \ell_x(p)$. Spatially resolved DBD body-force measurements and experimentally calibrated body-force models [23,26] show forcing-region geometries corresponding to aspect ratios of between 0.2 and 0.4. Accordingly, $\Lambda = 0.3$ is adopted here as a representative closure, giving $\delta_f \approx 0.66$ mm at atmospheric pressure. The pressure dependence of $\delta_f$ is then determined from the measured $\ell_x(p)$ by fitting the post-peak emission-intensity decay to

$$\overline{I}_n(x,p) = \overline{I}_{n,\infty}(p) + A \exp\left[-\left(\frac{x - x_0}{\ell_x(p)}\right)^{\nu(p)}\right], \tag{10}$$

(see Figure A1), where $x_0$ denotes the start of the decay and $\nu(p)$ characterizes the decay shape. In the absence of independent wall-normal measurements, the additional closure $\mu(p) = \nu(p)$ is adopted, corresponding to geometrically similar normalized streamwise and wall-normal distributions.

Table A1. Stretched-exponential fit parameters for streamwise plasma-emission decay.

| $p$ (kPa) | $\nu$ | $\ell_x$ (mm) | $R^2$ |
| --- | --- | --- | --- |
| 101 | 1.041 | 2.20 | 0.993 |
| 91 | 1.089 | 2.35 | 0.996 |
| 81 | 1.133 | 2.73 | 0.997 |
| 71 | 1.348 | 3.73 | 0.996 |
| 61 | 1.763 | 5.47 | 0.997 |
| 51 | 1.959 | 7.03 | 0.994 |
| 41 | 1.844 | 8.36 | 0.983 |
| 31 | 1.134 | 8.38 | 0.926 |
| 21 | 0.425 | 3.38 | 0.846 |

As expected, the fits show a pronounced increase in $\ell_x$ with decreasing pressure, from approximately 2.2 mm at atmospheric pressure to 8.4 mm at 31 kPa. At the higher pressures, $\nu \approx 1$, indicating an approximately exponential decay [27], whereas at intermediate pressures $\nu$ increases to approximately 1.3–2, indicating an increasingly non-exponential decay. At 21 kPa, however, the emission distribution exhibits a pronounced long tail and is poorly represented by a single stretched exponential ($\mathrm{R}^2 = 0.846$). The corresponding fitted values of $\ell_x$ and $\nu$ therefore no longer provide meaningful characteristic decay parameters, suggesting a change in discharge morphology or the emergence of multiple spatial scales. Consequently, the present scaling is restricted to $31 \le p \le 101$ kPa.

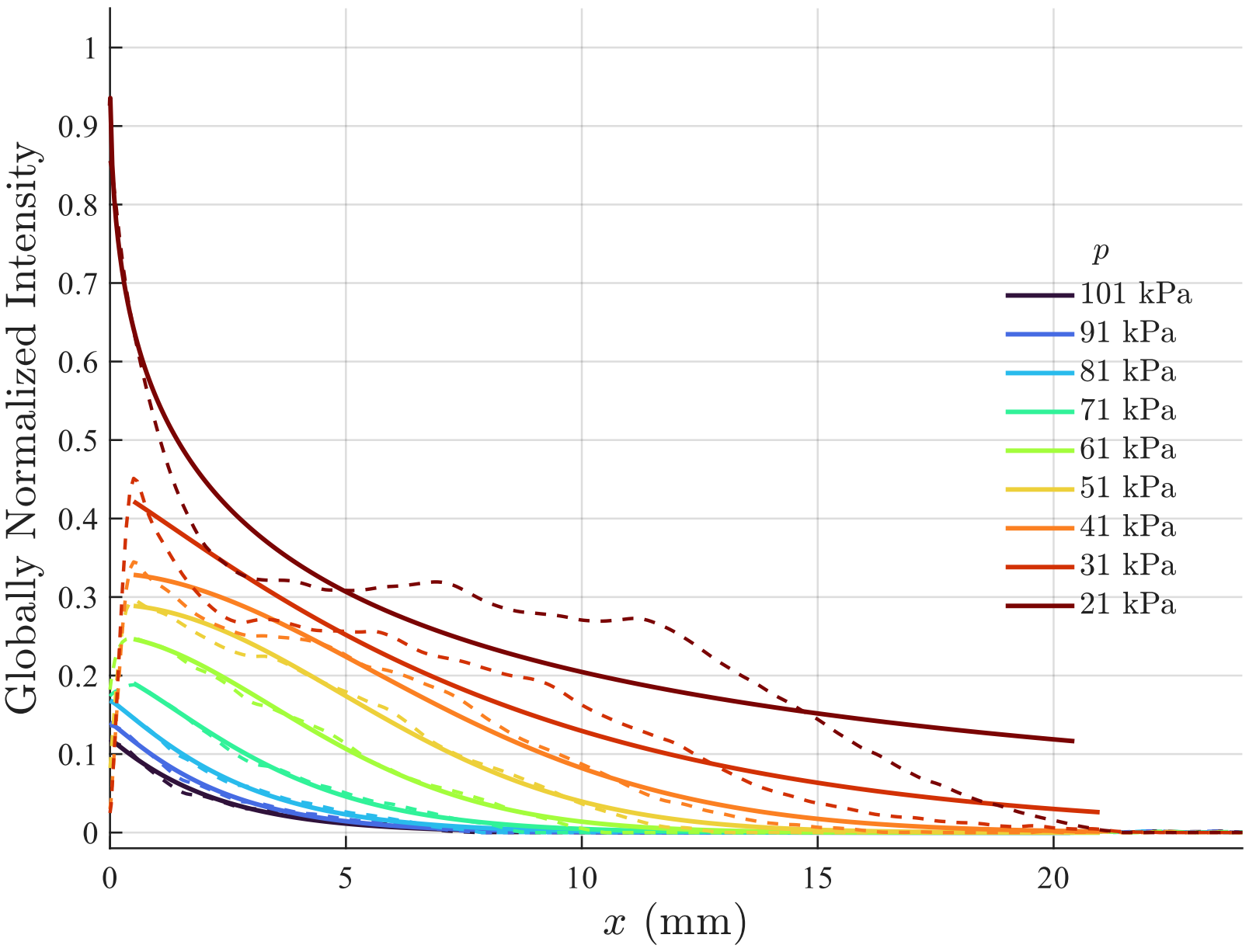

Figure A1. Streamwise decay of normalized plasma-emission intensity (solid lines) and stretched-exponential fits (dashed lines).